\documentclass[reprint, amsmath,amssymb,aps]{revtex4-2}

\usepackage{graphicx}
\usepackage{dcolumn}
\usepackage{bm}
\usepackage{hyperref}
\usepackage{xr-hyper}
\usepackage[mathlines]{lineno}

\begin{document}

\preprint{APS/123-QED}

\title{Glassy polaron dynamics in quasi-one-dimensional $\mathrm{Li_xFe_2Cl_8}$}

\newcommand{\ustcHefei}{School of Artificial Intelligence and Data Science, University of Science and Technology of China, Hefei 230026, China}
\newcommand{\ustcSuzhou}{Suzhou Institute for Advanced Research, University of Science and Technology of China, Suzhou 215123, China}
\newcommand{\suzhouLab}{Suzhou National Laboratory, Suzhou 215123, China}

\author{Dong Luan}
\affiliation{\ustcHefei}
\affiliation{\ustcSuzhou}
\author{Fengyu Xie}
\email{fengyu\_xie@ustc.edu.cn}
\affiliation{\ustcHefei}
\affiliation{\ustcSuzhou}
\author{Zhicheng Zhong}
\affiliation{\ustcHefei}
\affiliation{\ustcSuzhou}
\affiliation{\suzhouLab}

\date{\today}
\begin{abstract}
Low-dimensional materials often exhibit unusual physical properties arising from reduced dimensionality. In this work, we investigate polaron dynamics in quasi-one-dimensional Li$_x$Fe$_2$Cl$_8$, representing a recently reported cathode material with high Li-ion and electronic conductivities, through molecular dynamics simulations using a fine-tuned machine-learned force field (MLFF). We find that the polaron hopping frequency in Li$_x$Fe$_2$Cl$_8$ is approximately three times that in Li$_x$FePO$_4$, in qualitative agreement with experimental observations. Despite frequent local polaron hopping, the system exhibits persistent short-range charge correlations and remarkably slow collective charge relaxation. The site-averaged valence autocorrelation function decays more slowly than expected for Poissonian hopping, while short-wavelength charge fluctuations relax more slowly than long-wavelength modes. Furthermore, the distribution of local valence holding times exhibits a pronounced long tail, contrary to the behavior expected for simple diffusion. Cluster expansion analysis reveals competing nearest- and next-nearest-neighbor polaron interactions along the one-dimensional $\mathrm{FeCl_6}$ chains, giving rise to frustration and energetically competitive charge configurations. Together, these findings reveal glassy characteristics of polaron dynamics in Li$_x$Fe$_2$Cl$_8$ associated with frustrated polaron interactions, suggesting a regime of collective charge-carrier dynamics in low-dimensional materials beyond the conventional picture of independent polaron hopping.
\end{abstract}

\maketitle

\section{Introduction}

A glass is an out-of-equilibrium state of matter featuring a broad spectrum of relaxation time scales rather than a single characteristic relaxation time. Glassy behavior often arises from frustration, which means competing interactions cannot all be satisfied simultaneously\cite{amir2011electron}. Well-known examples include spin frustration in magnetic systems\cite{rougemaille2019cooperative,murphy2021exchange} and charge frustration in correlated electron systems\cite{dressel2020molecular,saito2024combined,terao2016hopping}. As charged quasiparticles coupled to local lattice distortions, small polarons interact both electrostatically and through the lattice. Competition among these interactions may therefore lead to frustration and glassy polaron dynamics. However, whether polarons in materials exhibit such dynamics remains an open question. Transition-metal cathode materials provide a testbed to explore this possibility. In these materials, charge carriers associated with mixed valence often self-trap as small polarons through coupling to local lattice distortions\cite{franchini2021polarons}, and electronic transport often occurs through thermally activated polaron hopping between transition-metal sites. Such polaron transport has been extensively studied in olivine $\mathrm{LiFePO_4}$ (LFPO)\cite{maxisch2006ab, johannes2012hole,ellis2006small, xieUncoveringCoupledIonicpolaronic2026}.

\begin{figure}
\includegraphics[scale=0.16]{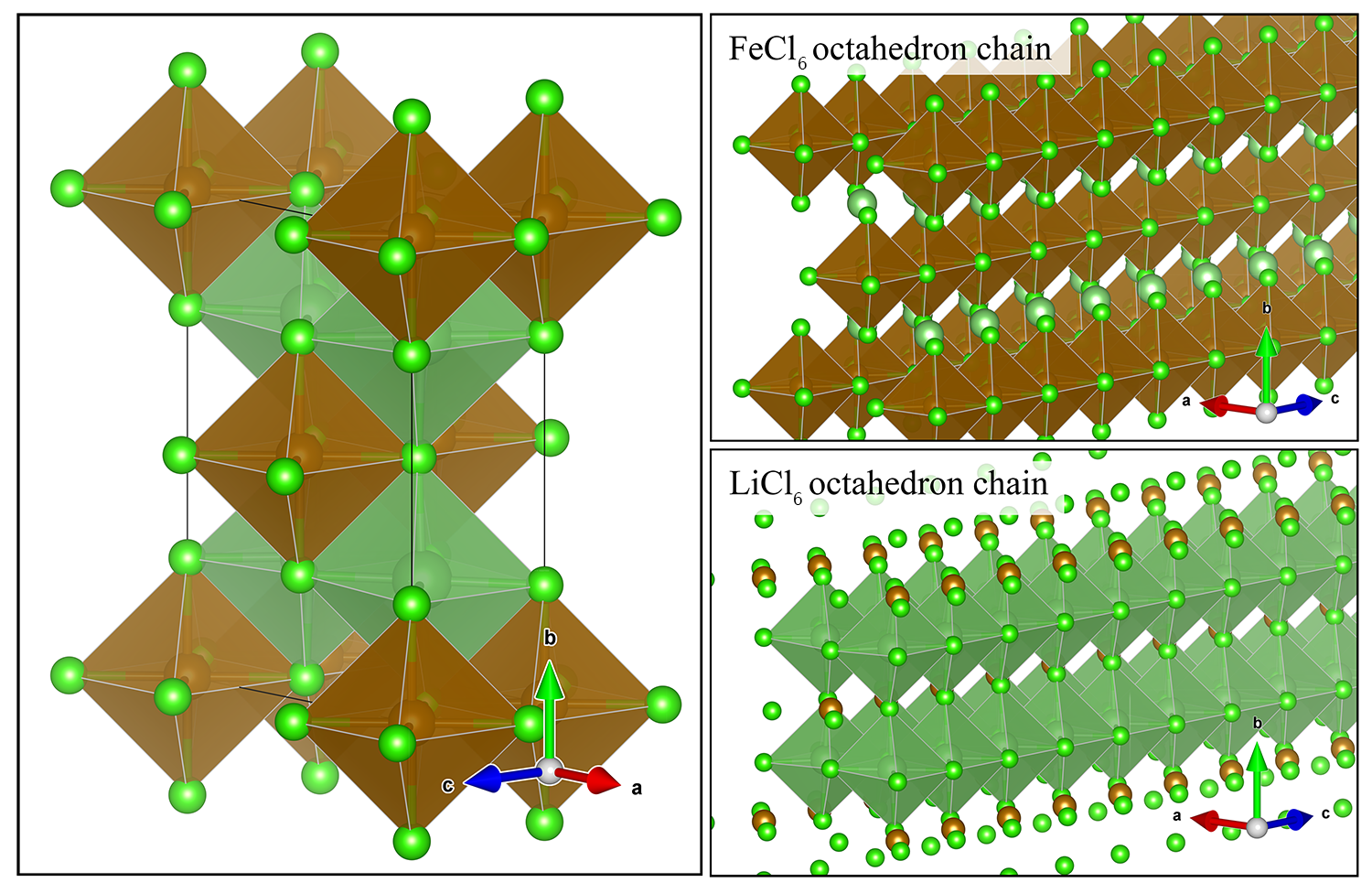}
\caption{Structural model of LFC. Left: A unit cell of fully lithiated $\mathrm{Li_4Fe_2Cl_8}$, used as an idealized parent structure derived from $\mathrm{Li_{1.3}Fe_{1.2}Cl_4}$ by neglecting Li--Fe antisite disorder and assuming full occupancy of the Li sites. Right: Chains of edge-sharing $\mathrm{FeCl_6}$ and $\mathrm{LiCl_6}$ octahedra extending along the $c$ axis.}
\label{fig:LiFeCl}
\end{figure}

Resolving coupled polaron--lattice dynamics requires both an accurate description of the potential energy surface and simulations over extended time and length scales. Sampling individual polaron hopping events using ab initio molecular dynamics (AIMD) is computationally prohibitive. Recent advances in machine-learned force fields (MLFFs) have made it possible to investigate polaron dynamics with near-first-principles accuracy on time and length scales beyond the reach of conventional first-principles simulations\cite{rnrn-zfqq}, particularly through the fine-tuning of pretrained MLFFs for specific materials\cite{wangPretrainingFinetuningDistillation2025, tompaFinetuningMLIPFoundation2026}.

Here, we investigate the collective dynamics of polarons using an idealized structural model of a recently reported all-in-one cathode material, $\mathrm{Li_{1.3}Fe_{1.2}Cl_4}$ (LFC)\cite{fu2025cost,Cui2024}, which adopts a quasi-one-dimensional crystal structure comprising chains of edge-sharing $\mathrm{FeCl_6}$ and $\mathrm{LiCl_6}$ octahedra (Fig.~\ref{fig:LiFeCl}). Through extended molecular dynamics (MD) simulations using a fine-tuned MLFF, we find that polarons in LFC hop approximately three times as frequently as those in LFPO, with a slightly lower apparent activation energy of 0.114~eV. Despite frequent local hopping events, the collective charge configurations in LFC exhibit remarkably slow relaxation. Several signatures of glassy dynamics are identified: short-range charge correlations persist over the simulation time scale; the site-averaged valence autocorrelation function decays more slowly than expected for independent Poissonian hopping; short-wavelength charge fluctuations relax more slowly than long-wavelength fluctuations, contrary to the behavior expected for simple diffusion; and the distribution of local valence holding times exhibits a broad tail with an apparent power-law regime characterized by an exponent of approximately $-1.23$. Cluster expansion (CE) analysis further reveals competing nearest- and next-nearest-neighbor polaron interactions along the $\mathrm{FeCl_6}$ chains, showing frustration in charge ordering as a possible microscopic origin of the observed glassy dynamics. Together, these findings suggest that frustrated polaron interactions in LFC give rise to a glassy dynamical regime beyond the conventional picture of independent polaron hopping.

\section{Methods}

\subsection{Identification of Fe valence}\label{Fe-valence}

In DFT calculations, the valence states of Fe atoms are identified from their local magnetic moments, with 3.7 \textasciitilde 3.8 $\mu_{\mathrm{B}}$ assigned to $\mathrm{Fe^{3+}}$ and 4.2 $\mu_{\mathrm{B}}$ assigned to $\mathrm{Fe^{2+}}$. Since the MLFF does not explicitly describe electronic degrees of freedom, Fe valence states in MLFF-based simulations are inferred from the mean Fe--Cl bond length $\bar{l}_{\mathrm{oct}}$ within each $\mathrm{FeCl_6}$ octahedron. The distribution of $\bar{l}_{\mathrm{oct}}$ is fitted using a two-component Gaussian mixture model for each simulation trajectory:
\begin{equation}
    P(\bar{l}_{\mathrm{oct}}) =
    \sum_{i=\mathrm{Fe^{3+}},\mathrm{Fe^{2+}}}
    \frac{w_i}{\sqrt{2\pi}\sigma_i}
    \exp\left[
    -\frac{(\bar{l}_{\mathrm{oct}}-l_i)^2}{2\sigma_i^2}
    \right],
\end{equation}
where $w_i$, $l_i$, and $\sigma_i$ are the weight, mean, and standard deviation of each Gaussian component, respectively. The two components with shorter and longer mean Fe--Cl bond lengths are assigned to $\mathrm{Fe^{3+}}$ and $\mathrm{Fe^{2+}}$, respectively. For a given $\bar{l}_{\mathrm{oct}}$, the posterior probability of belonging to the $\mathrm{Fe^{3+}}$ component is calculated using the fitted model. The Fe atom is assigned a valence of $+3$ if this probability exceeds 0.5 and $+2$ otherwise.

\subsection{DFT calculations}

All DFT calculations are performed using the Vienna Ab initio Simulation Package (VASP)\cite{KRESSE199615,PhysRevB.47.558,PhysRevB.54.11169,PhysRevB.59.1758}. The $\boldsymbol{k}$-point meshes are automatically generated using a reciprocal-space spacing parameter of 0.25~\AA$^{-1}$, and the plane-wave energy cutoff is set to 520~eV. The convergence criteria for electronic and ionic relaxation are $10^{-5}$~eV and $0.02$~eV/\AA, respectively. Exchange and correlation effects are described using the Perdew--Burke--Ernzerhof (PBE) functional\cite{PhysRevLett.77.3865} with a Hubbard $U$ correction\cite{PhysRevB.57.1505,PhysRevB.52.R5467} (Dudarev's simplified approach) of 5.3~eV applied to the Fe $3d$ orbitals\cite{MP1, MP2}. All calculations are spin-polarized. To initialize prescribed polaron configurations, the initial magnetic moments of $\mathrm{Fe^{2+}}$ and $\mathrm{Fe^{3+}}$ are set to 1.0 and 5.0~$\mu_{\mathrm{B}}$, respectively, and all the six Fe--Cl bonds of $\mathrm{Fe^{3+}}$ are shortened by 0.15~\AA~to promote charge localization and stabilize the target polaron configurations.

\subsection{MLFF fine-tuning}

The MLFF used for molecular dynamics simulations is developed using PFD-kit\cite{sbz6-btz8}, an automated workflow for model fine-tuning and distillation. Configurational sampling is performed using $1\times1\times4$ supercells containing eight Fe atoms for three Li compositions of $\mathrm{Li}_x\mathrm{Fe_2Cl_8}$ ($x=2$, 3, and 4). We adopt DPA-3.1-3M\cite{DPA3} as the pretrained model, with the fitting network initialized from the \texttt{MP\_traj\_v024\_alldata\_mixu} model branch. To improve the transferability of the MLFF across different thermodynamic conditions, configurations are sampled from NPT molecular dynamics simulations over temperatures ranging from 300 to 1000~K and pressures ranging from 1 to 500~bar. The sampled configurations are screened using QUESTS\cite{quests} based on information entropy to construct a diverse and compact training dataset. The selected configurations are labeled using DFT and incorporated into the training dataset for subsequent fine-tuning. This iterative procedure is repeated until the desired accuracy in energy and force predictions is achieved.

The final dataset comprises 963 configurations, with an approximate ratio of $1:2:1$ among the compositions $x=2$, 3, and 4. Pretrained model is finetuned for 120 epochs, with start and end learning rates of 1.0e-3 and 1.0e-6, respectively. The resulting MLFF achieves mean absolute errors of 2.75~meV/atom and 26.05~meV/\AA~for energies and forces, and the corresponding root mean squared errors are 3.94~meV/atom and 35.97~meV/\AA, respectively, on training dataset. Parity plots comparing the MLFF predictions with the reference DFT values are provided in Supplementary Fig.~\ref{fig:MLFF-vs-DFT}(a) and (b). Furthermore, the distributions of mean Fe--Cl bond lengths obtained from MLFF and DFT structural relaxations show good agreement (Supplementary Fig.~\ref{fig:MLFF-vs-DFT}(c)), demonstrating that the fine-tuned MLFF reproduces the local structural signatures associated with different Fe valence states.

\subsection{MD simulations}

MD simulations are performed using LAMMPS on a $3\times3\times8$ supercell of $\mathrm{Li_3Fe_2Cl_8}$ containing 936 atoms. All simulations are conducted in the NPT ensemble with a time step of 1~fs, a scalar pressure of 1~bar, and temperatures ranging from 300 to 700~K (Nose-Hoover thermostat and barostat). The temperature and pressure damping parameters are set to 100 and 1000~fs, respectively. Each simulation is performed for 35~ps, of which the first 10~ps are discarded for equilibration and the remaining 25~ps are used for statistical analysis.

\section{Results and discussion}
\subsection{High local polaron hopping rates in LFC}

\begin{figure}
\includegraphics[scale=0.7]{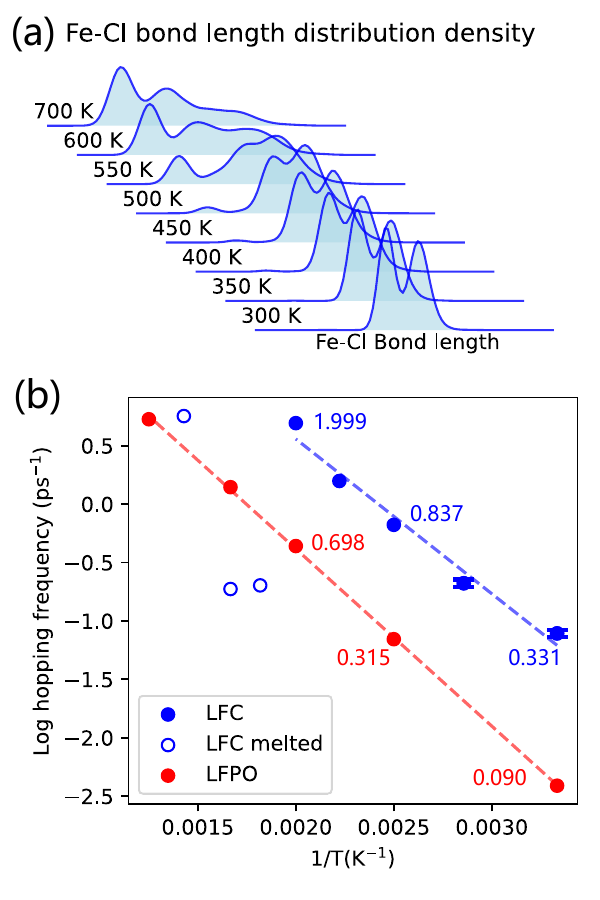}
\caption{Local polaron hopping kinetics in LFC. (a) Temperature-dependent distributions of the mean Fe--Cl bond length within the local coordination shell of each Fe atom. The two populations associated with $\mathrm{Fe^{2+}}$ and $\mathrm{Fe^{3+}}$ remain distinguishable up to 500~K, whereas an additional peak emerges upon melting at higher temperatures. (b) Arrhenius plots of polaron hopping frequencies in LFC and LFPO. The hopping frequencies of LFPO are reproduced from Xie et al.\cite{rnrn-zfqq} with permission. Simulations at 300 and 350~K are repeated three times, with error bars indicating the variation among independent simulations. Open symbols denote data obtained for molten LFC and are excluded from the Arrhenius fit. }
\label{fig:Ea}
\end{figure}

We perform a series of isothermal--isobaric (NPT) molecular dynamics simulations at different temperatures to characterize local polaron hopping kinetics in LFC. The valence state of each Fe atom is identified by the method mentioned in subsection \ref{Fe-valence}. As shown in Fig.~\ref{fig:Ea}(a), the two distinct bond-length populations remain distinguishable up to 500~K, despite increasing thermal broadening. At 550~K and above, an additional peak emerges at shorter Fe--Cl bond lengths, corresponding to the change in local Fe coordination upon melting of LFC. We therefore exclude the data obtained at these temperatures from the Arrhenius analysis of polaron hopping in crystalline LFC.

To minimize spurious valence hops arising from thermal fluctuations, we smooth the bond-length trajectories over a time window of $t_r=80$~fs and count a valence change as a hopping event only if the newly assigned valence state persists for at least $t_r$. Figure~\ref{fig:Ea}(b) shows the calculated polaron hopping frequencies in LFC and LFPO as functions of reciprocal temperature. Fitting the LFC data to the Arrhenius relation, $r=A\exp(-E_a/k_\mathrm{B}T)$, yields an apparent activation energy of $E_a=0.114$~eV and a pre-exponential factor of $A=24.7$~ps$^{-1}$. In comparison, LFPO exhibits a slightly higher activation energy ($E_a=0.131$~eV) and a lower pre-exponential factor, resulting in substantially lower polaron hopping frequencies over the investigated temperature range. The higher polaron hopping frequency in LFC is qualitatively consistent with its experimentally observed higher electronic conductivity relative to LFPO.

\subsection{Glassy polaron dynamics in LFC}
\begin{figure*}
\includegraphics[scale=0.6]{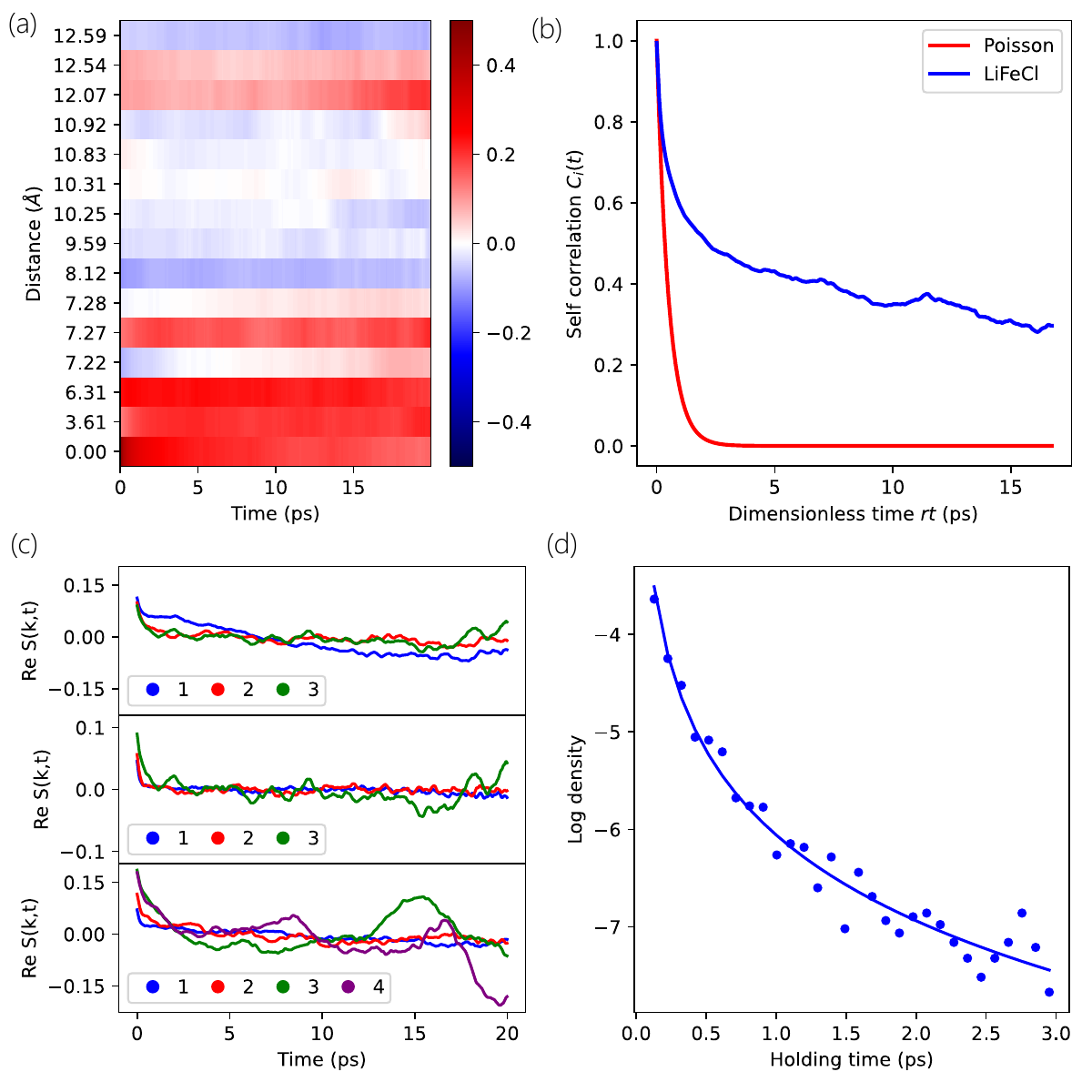}
\caption{Charge relaxation and local event statistics in $\mathrm{Li_3Fe_2Cl_8}$, calculated at 400~K. (a) Time-dependent correlations $S_{ij}(t)$ resolved by pair separation $d_{ij}$. (b) Site-averaged valence autocorrelation function of LFC (blue line)  compared with the prediction for a Poisson process (red line). (c) Real part of the dynamic structure factor $S(\boldsymbol{k},t)$ for wave vectors along $a$, $b$, and $c$. The index $n$ gives the wave-vector magnitude in units of the smallest nonzero magnitude along each direction. (d) Logarithm of the probability density $\psi(\tau)$ of holding times between valence changes.}
\label{fig:galss_dynamics}
\end{figure*}

1. \textbf{Persistent charge correlations}. To investigate the spatial and temporal evolution of collective charge configurations in LFC, we define a time-dependent spatial charge correlation function in terms of the valence pseudospins:
\begin{equation}
    S_{ij}(t) = \langle S_i(t) S_j(0) \rangle,
\end{equation}
which measures the correlation between the valence state at site $i$ at time $t$ and that at site $j$ at time zero. Figure~\ref{fig:galss_dynamics}(a) shows $S_{ij}(t)$ averaged over pairs of Fe sites at different separations $d_{ij}$. Positive charge correlations are observed for intersite distances up to 6.31~\AA, including nearest-neighbor Fe pairs along the $b$ and $c$ axes. Remarkably, these correlations exhibit little decay over a time scale of 20~ps, despite frequent local polaron hopping events (see Supplementary Fig.~\ref{fig:snaphot} for a representative snapshot).

To further quantify the persistence of local valence states, we calculate the site-averaged valence autocorrelation function:
\begin{equation}
    C(t) = \frac{1}{N_{\mathrm{Fe}}}\sum_i
    \langle S_i(t_0+t)S_i(t_0)\rangle - \bar{S}^2,
\end{equation}
where the angular brackets denote averaging over time origins $t_0$ and $\bar{S}$ is the mean valence pseudospin. For independent and symmetric valence transitions occurring at a uniform rate $r$ according to a Poisson process, the normalized autocorrelation function is expected to decay exponentially as $\exp(-2rt)$. In contrast, the autocorrelation function in LFC exhibits a rapid initial decay followed by a much slower relaxation, with substantial correlations persisting even after several characteristic hopping times [Fig.~\ref{fig:galss_dynamics}(b)].

The persistence of both spatial and temporal charge correlations indicates that frequent local polaron hopping events do not efficiently relax the collective charge configurations, revealing a separation between the time scales of local hopping and collective relaxation. This departure from the conventional picture of independent polaron hopping motivates a closer examination of the spatial and temporal heterogeneity of polaron dynamics.

2. \textbf{Reciprocal-space dependence of charge relaxation}. To investigate how the relaxation of charge configurations depends on spatial wavelength, we calculate the time-dependent charge structure factor $S(\boldsymbol{k},t)$. Letting $n_i(t)=[1+S_i(t)]/2$ denote the occupation number of $\mathrm{Fe^{3+}}$ at site $i$, we define
\begin{equation}
    S(\boldsymbol{k},t)=\langle\delta\tilde n(\boldsymbol{k},t)\delta\tilde n(-\boldsymbol{k},0)\rangle,
\end{equation}
where
\begin{equation}
\begin{aligned}
    \tilde n(\boldsymbol{k},t)&=\sum_i n_i(t)e^{-i\boldsymbol{k}\cdot\boldsymbol{r}_i},\\
    \delta\tilde n(\boldsymbol{k},t)&=\tilde n(\boldsymbol{k},t)-\langle\tilde n(\boldsymbol{k})\rangle.
\end{aligned}
\end{equation}
For conventional diffusion with an isotropic diffusion coefficient $D$, the normalized structure factor is expected to decay in the long-wavelength limit as
\begin{equation}
    \frac{S(\boldsymbol{k},t)}{S(\boldsymbol{k},0)}
    =\exp(-Dk^2t),\qquad k=|\boldsymbol{k}|.
\end{equation}
The characteristic relaxation time thus scales as $k^{-2}$, such that doubling the wave number along a given direction reduces the relaxation time by a factor of four. In contrast, the charge fluctuations in LFC exhibit the opposite trend along both the $b$ and $c$ directions [Fig.~\ref{fig:galss_dynamics}(c)]: modes with larger wave numbers relax more slowly and retain substantial correlations even at the longest simulation times. This anomalously slow relaxation of short-wavelength fluctuations is consistent with the persistence of short-range charge correlations observed in real space, further highlighting the collective nature of polaron dynamics in LFC beyond conventional diffusion.

\begin{table}[b]
\caption{\label{tab:holding_time}
Fitted coefficients of $\log \psi(\tau)=a_0 + a_1\tau + a_2\log \tau$.
}
\begin{ruledtabular}
\begin{tabular}{lll}
 & Coefficient & $t$-value \\
\colrule
$a_0$ & -6.029 & -36.53  \\
$a_1$ & -0.029 & -0.238 \\
$a_2$ & -1.229 & -9.611 \\
\end{tabular}
\end{ruledtabular}
\end{table}

3. \textbf{Long-tailed distribution of local valence holding times}.
To further characterize the temporal heterogeneity of polaron dynamics in LFC, we examine the probability density $\psi(\tau)$ of the local valence holding time $\tau$, defined as the time interval between two successive valence changes at a given Fe site. For independent valence transitions occurring at a constant rate $r$, the holding times are expected to follow an exponential distribution, $\psi(\tau)=r\exp(-r\tau)$. In contrast, the holding-time distribution in LFC exhibits a pronounced long tail [Fig.~\ref{fig:galss_dynamics}(d)].

To characterize the functional form of the tail, we fit the distribution using
\begin{equation}
    \log\psi(\tau)=a_0+a_1\tau+a_2\log\tau,
\end{equation}
which allows for a power-law distribution with an exponential cutoff. As shown in Table~\ref{tab:holding_time}, the fitted coefficient $a_1$ is not statistically distinguishable from zero at the significance level of $\alpha=0.05$ ($t=-0.238$), suggesting that the observed tail is consistent with a power-law dependence, $\psi(\tau)\sim\tau^{-1.23}$, over the accessible time scales.

The temporal heterogeneity of polaron hopping can be further understood in terms of the hazard function,
\begin{equation}
    h(\tau)=\frac{\psi(\tau)}
    {\displaystyle\int_\tau^\infty\psi(\tau')\,d\tau'},
\end{equation}
which measures the instantaneous rate of a valence change conditioned on the current valence state having persisted for a duration $\tau$. Whereas the hazard function is constant for Poissonian hopping, a decreasing hazard function (see Supplementary Information~\ref{SI:proof}) indicates that a valence state becomes increasingly unlikely to change the longer it has persisted. This behavior is consistent with the coexistence of frequent local valence changes and long-lived valence states.

If extended to the asymptotic limit, the observed power-law distribution with an exponent of approximately $1.23$ would imply a divergent mean holding time. Such broad distributions of holding times are characteristic of trapping dynamics in complex energy landscapes with a broad distribution of escape barriers. These observations provide further evidence for glassy polaron dynamics in LFC.

\subsection{Frustrated polaron interactions}

\begin{figure}
\includegraphics[scale=0.6]{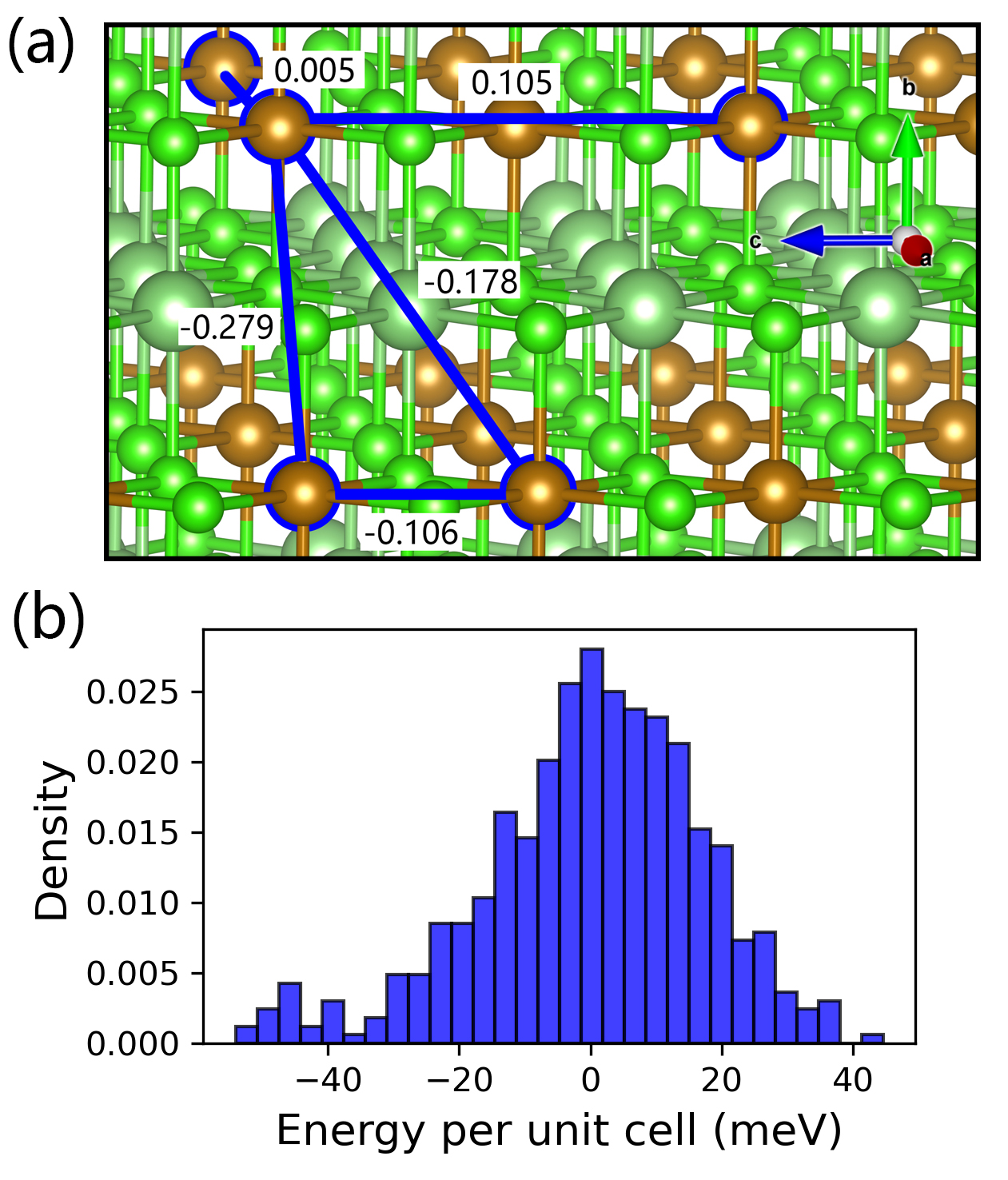}
\caption{Configurational energetics and ECIs in $\mathrm{Li_3Fe_2Cl_8}$. (a) Pairwise ECIs between Fe sites obtained from the cluster expansion model, in units of eV. (b) Distribution of configurational energies relative to their mean. Of the 500 randomly generated Li-vacancy and Fe-valence configurations in a $2\times2\times4$ supercell, 226 retain an average Fe valence of $+2.5$ after relaxation and are included in the distribution. }
\label{fig:spin_frust}
\end{figure}

Figure~\ref{fig:spin_frust}(b) shows the distribution of configurational energies obtained by relaxing randomly generated Li-vacancy and Fe-valence configurations in $\mathrm{Li_3Fe_2Cl_8}$. Despite the configurational diversity, the energies of most configurations fall within approximately 30~meV per unit cell of the sample mean, indicating the presence of a large number of energetically competing configurations.

To understand the microscopic origin of this observation, we construct a CE model using \textsc{smol}\cite{barroso2022smol,ONG2013314,SANCHEZ1984334}, retaining clusters up to two-body order with a pair cutoff of 7.5~\AA. The valence states of Fe are represented by pseudospin variables $S_i$, with $S_i=+1$ and $-1$ corresponding to $\mathrm{Fe^{3+}}$ and $\mathrm{Fe^{2+}}$, respectively. As shown in Fig.~\ref{fig:spin_frust}(a), the effective cluster interactions (ECIs) for nearest- and next-nearest-neighbor Fe pairs along each $\mathrm{FeCl_6}$ chain are $-0.106$ and $+0.105$~eV, respectively. The negative nearest-neighbor ECI favors identical valence states, whereas the positive next-nearest-neighbor ECI favors opposite valence states. For a segment of three consecutive Fe sites along a chain, satisfying both nearest-neighbor interactions necessarily violates the next-nearest-neighbor interaction. The competing preferences and comparable magnitudes of these interactions give rise to frustration in charge ordering, allowing distinct local valence configurations to be energetically comparable. Such frustrated polaron interactions are consistent with the narrow distribution of configurational energies in Fig.~\ref{fig:spin_frust}(b) and may give rise to glassy polaron dynamics in LFC.

\section{Conclusion}

In this work, we investigate polaron dynamics in quasi-one-dimensional LFC through large-scale MD simulations using a fine-tuned MLFF. We find that the local polaron hopping frequency in LFC is approximately three times that in LFPO, in qualitative agreement with the experimentally observed higher electronic conductivity of LFC. Despite the frequent local hopping events, polaron dynamics in LFC exhibits distinct glassy characteristics, including persistent short-range charge correlations, slower relaxation of short-wavelength charge fluctuations than that of long-wavelength modes along the $b$ and $c$ directions, and a long-tailed distribution of local valence holding times that deviates from the exponential distribution expected for independent hopping. CE analysis identifies competing nearest- and next-nearest-neighbor polaron interactions as a possible microscopic origin of these glassy characteristics. This interpretation is consistent with the presence of numerous energetically competitive Li-vacancy and charge configurations, and the resulting frustration is analogous to that in magnetic systems. Together, these findings reveal a glassy regime of polaron dynamics in quasi-one-dimensional LFC beyond the conventional picture of independent, thermally activated hopping.

Despite these findings, the present study does not yet provide a quantitative explanation for the high electronic conductivity of LFC. Describing electronic transport in transition-metal compounds remains challenging due to the strong electronic correlations and possible nonadiabatic effects involved in coupled ionic and electronic dynamics. Moreover, the MLFF employed in this work does not explicitly represent electronic charge states, which are instead inferred from local lattice distortions. How the observed glassy polaron dynamics influences macroscopic charge transport therefore remains an open question. Addressing this question will require further developments in simulation methods that explicitly describe electronic charge states and their dynamics while accounting for electronic correlations and potential nonadiabatic effects.

\appendix
\section{Proof that the hazard function is non-increasing}\label{SI:proof}

Let $\psi(\tau)$ be the probability density of the holding time $\tau$ and assume $\log f(\tau)$ is convex, then $\psi'(\tau)/psi(\tau)$ monotonically increases
\begin{equation}
    \frac{\psi'(t)}{\psi(t)} \geq \frac{\psi'(\tau)}{\psi(\tau)},\quad t\geq \tau
\end{equation}
Since $\psi(\tau) > 0$ and $\psi(\tau\rightarrow \infty) = 0$, we have 
\begin{equation}
    \int_{\tau}^{\infty} \psi'(t)\mathrm{d}t \geq \frac{\psi'(\tau)}{\psi(\tau)} \int_{\tau}^{\infty} \psi(t)\mathrm{d}t,
\end{equation}
therefore
\begin{equation}
    \psi'(\tau)\int_{\tau}^{\infty} \psi(t)\mathrm{d}t + \psi^2(\tau) \leq 0
\label{equ:hazard}
\end{equation}
Given the hazard function $h(\tau) = \psi(\tau)/\int_{\tau}^{\infty} \psi(t)\mathrm{d}t$, Equation~\ref{equ:hazard} implies that $h'(\tau) \leq 0$. 

\begin{figure}
\includegraphics[scale=0.1]{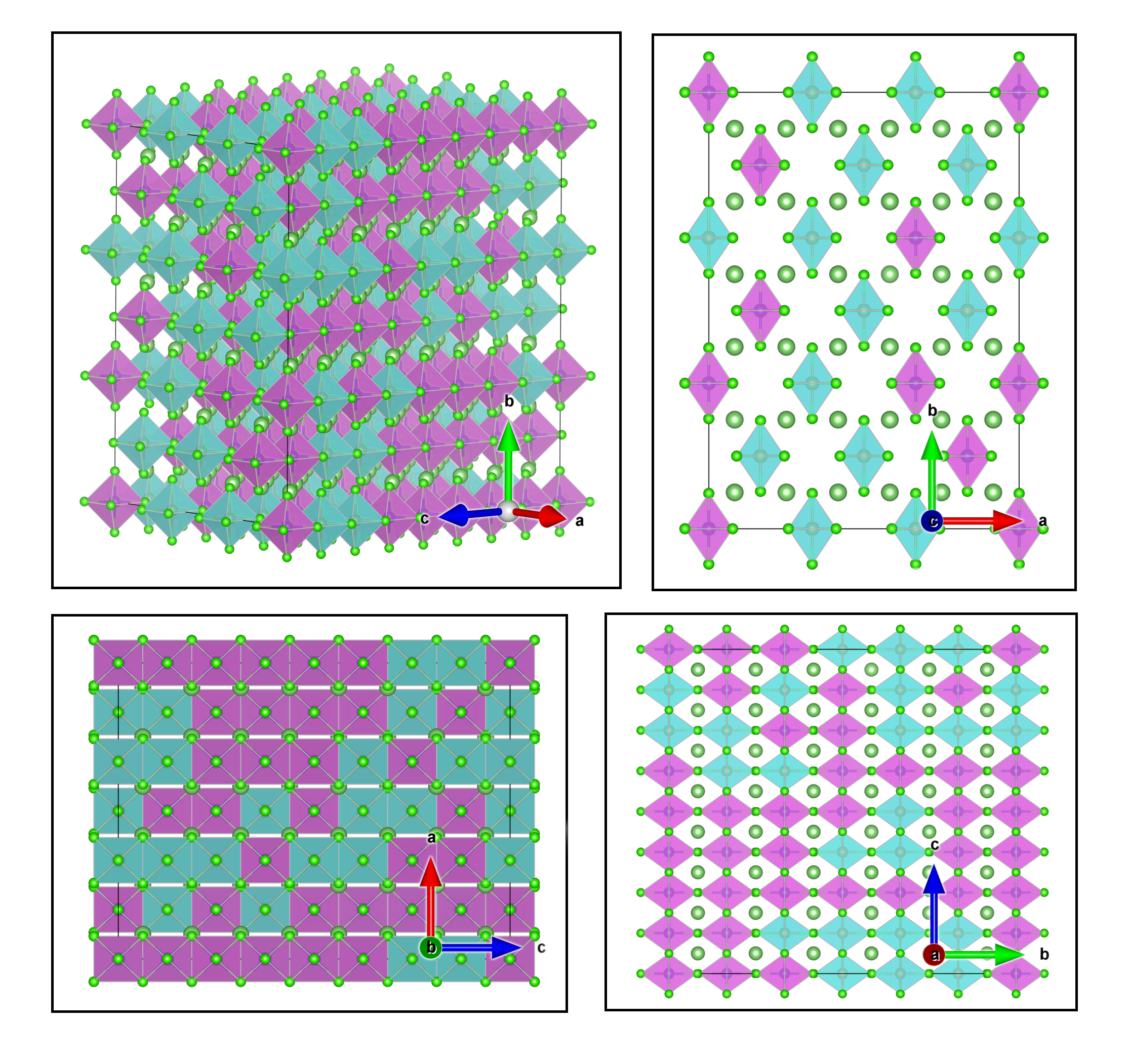}
\caption{A snapshot of polaron configurations from an MD trajectory in LFC at 400~K. Light-blue and light-red octahedra represent Fe$^{3+}$ and Fe$^{2+}$, respectively.}
\label{fig:snaphot}
\end{figure}

\section{Representative snapshots from an MD simulation in LFC}
Fig \ref{fig:snaphot} shows a snapshot from an MD trajectory in LFC at 400~K. Along the $b$ and $c$ axes, Fe atoms with the same valence show a clear tendency to form short-ranged aggregates.

\section{Validation of the fine-tuned MLFF against DFT}

\begin{figure*}
\includegraphics[scale=0.51]{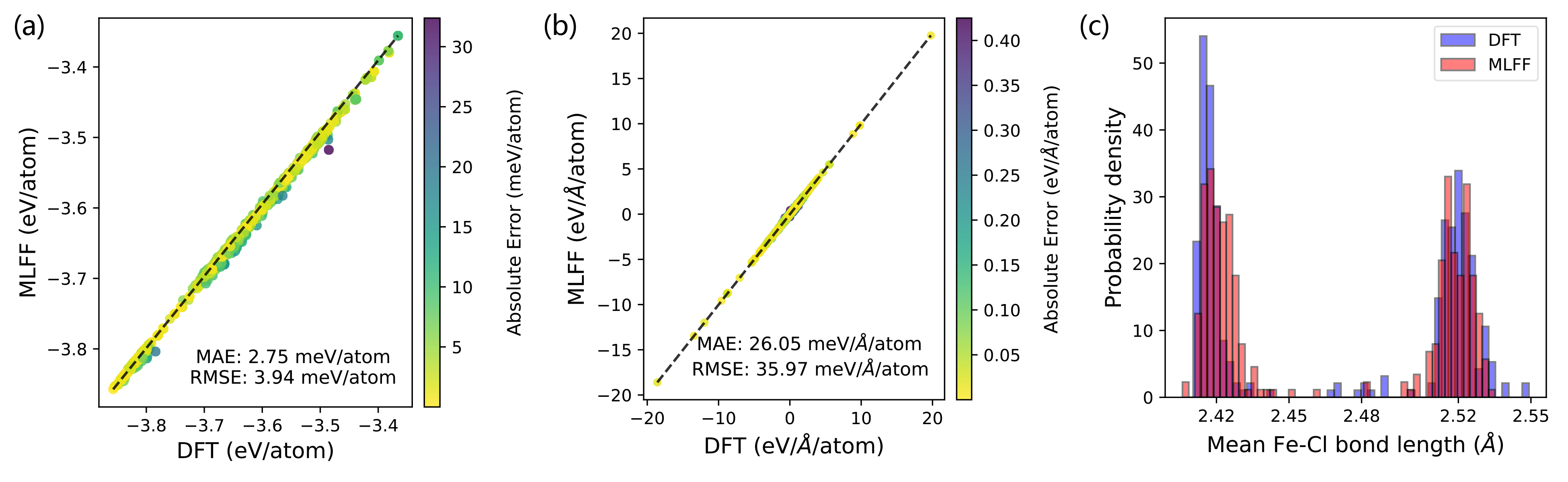}
\caption{(a) and (b) The parity plots between DFT calculated and MLFF fitted energies and forces. (c) The distributions of mean Fe-Cl bond length in the relaxed structures got by DFT and MLFF.}
\label{fig:MLFF-vs-DFT}
\end{figure*}

Figure~\ref{fig:MLFF-vs-DFT} shows parity plots comparing the energies and forces predicted by the fine-tuned MLFF with the corresponding DFT values. The root-mean-square errors (RMSEs) in energies and forces are 3.94~meV/atom and 35.97~meV/\AA, respectively.

To further assess the ability of the MLFF to reproduce polaron configurations, we initialize distinct polaron configurations in a $1\times1\times6$ supercell of composition $\mathrm{Li_3Fe_2Cl_8}$ and perform independent structural relaxations using both the fine-tuned MLFF and DFT. Figure~\ref{fig:MLFF-vs-DFT}(c) shows the distributions of mean Fe--Cl bond lengths ($\bar{l}_{\mathrm{oct}}$) in the relaxed structures. The two peaks associated with $\mathrm{Fe^{3+}}$ and $\mathrm{Fe^{2+}}$ are in good agreement between the two methods. The valence assignments agree for 83.5\% of the Fe sites in structures independently relaxed using the MLFF and DFT. This agreement increases to 92.3\% when the MLFF relaxations are initialized from the corresponding DFT-relaxed structures. These results demonstrate that the fine-tuned MLFF not only accurately reproduces DFT energies and forces but also captures the local structural distortions associated with different Fe valence states, supporting its application to the study of polaron dynamics in LFC.

\begin{acknowledgments}
This work was supported by the National Key R\&D Program of China (Grant Nos. 2025YFF0521700 and 2022YFA1403000), and the National Natural Science Foundation of China (Grant Nos. 22503104, 12374096, 12604372 and 92477114), and the Jiangsu Funding Program for Excellent Postdoctoral Talent. Z.~Zhong thanks the Suzhou Innovation and Entrepreneurship Leading Talent Program and the Gusu Leadership Program (Grant No. ZXL2025304) for their support.

\end{acknowledgments}

\nocite{*}
\bibliography{apssamp}

\end{document}